\documentclass[5p,times]{elsarticle}
\usepackage{amsmath,amssymb,bm}
\usepackage{graphicx}
\usepackage{booktabs}
\usepackage[colorlinks=true,linkcolor=blue,citecolor=blue,urlcolor=blue]{hyperref}
\newcommand{\nuc}[2]{${}^{#1}$#2}
\newcommand{\Qa}{Q_\alpha}
\journal{Physics Letters B}

\begin{document}
\begin{frontmatter}

\title{Non-unique deformation from \texorpdfstring{$\alpha$}{alpha}-decay fine structure:\\ a Bayesian coupled-channels analysis of \texorpdfstring{\nuc{252}{Cf}}{252Cf}}

\author[a]{Jizheng Bo}
\address[a]{School of Physics Science and Engineering, Tongji University, Shanghai 200092, China}

\begin{abstract}
$\alpha$-decay fine structure is sensitive to the deformation of the daughter nucleus, but extracting deformation parameters from it is an inverse problem whose uniqueness is generally not examined. A Bayesian coupled-channels analysis of the $\alpha$ decay of \nuc{252}{Cf} to the $0^+$--$6^+$ members of the ground-state band of \nuc{248}{Cm} is performed, with an eigenvector-continuation emulator making the sampling tractable. The posterior splits into two disconnected solutions, $(\beta_2,\beta_4)\approx(0.16,+0.06)$ and $(0.19,-0.04)$, separated by an avoided crossing between $\alpha$-cluster eigenstates of different orientation. Both reproduce the half-life and the $2^+$ branch; they differ in the weak $4^+$ and $6^+$ branches. The Bayesian evidence favors the second solution with a Bayes factor of about 5, and favors a negative $\beta_4$ of the $\alpha$--daughter potential by a factor of about 19. Independently of the decay data, the favored solution reproduces the measured quadrupole moment of \nuc{248}{Cm}. A more precise measurement of the $4^+$ $\alpha$ intensity would distinguish the two solutions.
\end{abstract}

\end{frontmatter}

\section{Introduction}

{\emergencystretch=1em
The relative intensities with which a deformed even--even emitter populates the $0^+,2^+,4^+,\dots$ members of the daughter ground-state band (the fine structure of $\alpha$ decay) are determined by the quadrupole and hexadecapole couplings between the $\alpha$ particle and the deformed daughter during barrier penetration. Coupled-channels models reproduce these intensities in actinides and superheavy nuclei with deformation parameters from mass models or fits to the data~\cite{NiRen2010,NiRen2011,NiRen2012,Delion2018,ChengXu2024}; conversely, the measured intensities can be used to determine $\beta_2$ and $\beta_4$. Two questions are then generally not addressed: how precisely the data constrain $\beta_2$ and $\beta_4$ when the other model parameters also vary, and whether more than one deformation is consistent with the data.

Bayesian inference addresses both questions: the posterior describes all parameter sets compatible with the data, and the evidence quantifies the support for disconnected solutions~\cite{KassRaftery1995,Phillips2021}. It has been applied to $\alpha$-decay half-lives~\cite{Zhu2025,Bo2026} and to deformations from sub-barrier fusion~\cite{Liao2026}, but, to date, not to $\alpha$-decay fine structure, where the sampling requires $10^5$--$10^6$ quasibound coupled-channels solutions.

This Letter presents such an analysis for the $\alpha$ decay of \nuc{252}{Cf} to the $0^+$--$6^+$ states of \nuc{248}{Cm}~\cite{Nesaraja2025,ENSDF252}, using an eigenvector-continuation emulator~\cite{Frame2018,Konig2020} to reduce the computational cost. It shows that the data admit two disconnected deformation solutions, explains their origin, and identifies with the Bayesian evidence the more probable one, $(\beta_2,\beta_4)\approx(0.19,-0.04)$, which predicts the measured quadrupole moment of \nuc{248}{Cm}.\par}

\section{Model and inference}\label{sec:model}
\subsection{Coupled-channels equations}
The $0^+$ ground state of \nuc{252}{Cf} decays to the $0^+$, $2^+$, $4^+$ and $6^+$ states of the $K=0$ ground-state band of \nuc{248}{Cm}. The radial wave functions of the $\alpha$--daughter relative motion obey the coupled equations
\begin{equation}
\Big[-\frac{\hbar^2}{2\mu}\frac{d^2}{dr^2}+\frac{\hbar^2\ell(\ell+1)}{2\mu r^2}+\varepsilon_\ell-E\Big]u_\ell+\sum_{\ell'}V_{\ell\ell'}(r)\,u_{\ell'}=0,
\label{eq:cc}
\end{equation}
where $u_\ell(r)$ is the radial wave function in channel $\ell$; $r$ is the distance between the centers of mass of the $\alpha$ particle and the daughter; $\ell$ is the orbital angular momentum of the $\alpha$ particle, equal to the spin $I$ of the daughter state ($\ell=0,2,4,6$); $\mu$ is the reduced mass of the $\alpha$--daughter system; $E$ is the energy of the relative motion above the $\alpha+{}^{248}$Cm$(0^+)$ threshold ($E=\Qa$ for the decaying state); $\varepsilon_\ell$ is the excitation energy of the daughter state with $I=\ell$; and $V_{\ell\ell'}(r)$ is the matrix element between channels $\ell$ and $\ell'$ of the $\alpha$--daughter potential, which consists of the nuclear part $V^N_{\ell\ell'}$ (Sec.~\ref{sec:vn}) and the Coulomb part $V^C_{\ell\ell'}$ (Sec.~\ref{sec:vc}).

\subsection{Nuclear potential}\label{sec:vn}
The radius of the Woods--Saxon potential is replaced by the operator~\cite{NiRen2010}
\begin{equation}
R\to R_0+\hat O=R_0+\beta_2R_dY_{20}+\beta_4R_dY_{40},
\label{eq:O}
\end{equation}
and the nuclear potential is
\begin{equation}
V_N(r,\hat O)=-\frac{V_0}{1+\exp[(r-R_0-\hat O)/a]},
\label{eq:ws}
\end{equation}
where $V_0$, $R_0$ and $a$ are the depth, radius and diffuseness; $\beta_\lambda$, with multipole order $\lambda=2$ (quadrupole) and $\lambda=4$ (hexadecapole), are the deformation parameters of the $\alpha$--daughter potential; $Y_{\lambda0}$ are spherical harmonics of the direction of the $\alpha$ particle relative to the symmetry axis of the daughter; and $R_d$ is the daughter radius. The matrix elements of $\hat O$ between the channel states $|\ell0\rangle$ and $|\ell'0\rangle$ are
\begin{equation}
\hat O_{\ell\ell'}=\sum_{\lambda=2,4}\sqrt{\frac{(2\lambda+1)(2\ell+1)}{4\pi(2\ell'+1)}}\,\beta_\lambda R_d\,[\langle\ell,0,\lambda,0|\ell',0\rangle]^2,
\label{eq:Oll}
\end{equation}
where $\langle\ell,0,\lambda,0|\ell',0\rangle$ is a Clebsch--Gordan coefficient. With the eigenvalues $\lambda_\kappa$ and eigenvectors $|\kappa\rangle$ of this matrix, the nuclear coupling potential is~\cite{NiRen2010}
\begin{equation}
V^N_{\ell\ell'}(r)=\langle\ell0|V_N(r,\hat O)|\ell'0\rangle=\sum_\kappa\langle\ell0|\kappa\rangle\langle\kappa|\ell'0\rangle\,V_N(r,\lambda_\kappa).
\label{eq:vn}
\end{equation}
Here $\lambda_\kappa$ is the shift of the surface seen by the $\alpha$ particle in orientation $\kappa$, and $|\kappa\rangle$ is the channel content of that orientation (an orientation family). For $\beta_2>0$ the orientation with the most negative $\lambda_\kappa$, in which the $\alpha$ particle lies near the equator of the daughter, is called the waist. The probability of orientation $\kappa$ in a state with normalized interior radial functions is $\int_0^{a_m}\big|\sum_\ell\langle\kappa|\ell0\rangle u_\ell(r)\big|^2dr$, with $a_m$ the matching radius of Sec.~\ref{sec:numerics}.

\subsection{Coulomb potential}\label{sec:vc}
To first order in $\beta_\lambda$, the Coulomb coupling potential is~\cite{NiRen2010}
\begin{equation}
\begin{split}
V^C_{\ell\ell'}(r)={}&Z_\alpha Z_de^2\times
\left\{\begin{array}{ll}(3-r^2/R_C^2)/(2R_C), & r<R_C\\ 1/r, & r\ge R_C\end{array}\right\}\,\delta_{\ell\ell'}\\
&+\sum_{\lambda=2,4}\frac{3Z_\alpha Z_de^2}{2\lambda+1}\times
\left\{\begin{array}{ll} r^\lambda/R_C^{\lambda+1}, & r<R_C\\ R_C^\lambda/r^{\lambda+1}, & r\ge R_C\end{array}\right\}\\
&\times\beta_\lambda\sqrt{\frac{(2\lambda+1)(2\ell+1)}{4\pi(2\ell'+1)}}\,[\langle\ell,0,\lambda,0|\ell',0\rangle]^2,
\end{split}
\label{eq:coul}
\end{equation}
where $R_C$ is the Coulomb radius, $Z_\alpha$ and $Z_d$ are the charge numbers of the $\alpha$ particle and the daughter, $e^2$ is the squared elementary charge, and $\delta_{\ell\ell'}$ is the Kronecker delta.

\subsection{Quasibound state, widths and half-life}\label{sec:numerics}
Equation~\eqref{eq:cc} is solved in an interior region $0\le r\le a_m$ and an exterior region $a_m\le r\le R_{\rm out}$, where $a_m$ is the matching radius (outside $R_C$, under the Coulomb barrier) and $R_{\rm out}$ the outer radius.

\emph{Exterior.} The exterior wave function $u=(u_0,u_2,u_4,u_6)^{\mathrm T}$ is
\begin{equation}
u(r)=\bm H^+(r)\,\bm A,\qquad r\ge a_m,
\label{eq:ext}
\end{equation}
where $\bm H^+(r)$ is the matrix of outgoing solutions: its element $H^+_{\ell\ell'}(r)$ is the radial wave function in channel $\ell$ of the solution of Eq.~\eqref{eq:cc} that has an outgoing wave only in channel $\ell'$, obtained by integrating Eq.~\eqref{eq:cc} inward from $H^+_{\ell\ell'}(r)=\delta_{\ell\ell'}H^+_\ell(\eta_\ell,k_\ell r)$ at $r=R_{\rm out}$; $H^+_\ell=G_\ell+iF_\ell$ is the outgoing Coulomb function, $k_\ell=\sqrt{2\mu(E-\varepsilon_\ell)}/\hbar$ the wave number and $\eta_\ell=Z_\alpha Z_de^2\mu/(\hbar^2k_\ell)$ the Sommerfeld parameter of channel $\ell$; and $A_\ell$ is the amplitude of the outgoing wave in channel $\ell$.

\emph{Interior.} For $r\le a_m$, each $u_\ell$ is expanded in $N$ regularized Lagrange--Legendre functions~\cite{Baye2015}. With the Bloch operator $\mathcal L(B)$, whose elements are $\mathcal L_{\ell\ell'}(B)=\frac{\hbar^2}{2\mu}\,\delta(r-a_m)\big(\delta_{\ell\ell'}\frac{d}{dr}-B_{\ell\ell'}\big)$ and which imposes $u'(a_m)=B\,u(a_m)$ with $B$ the real symmetric boundary matrix~\cite{DescouvemontBaye2010,Descouvemont2016}, Eq.~\eqref{eq:cc} becomes
\begin{equation}
h(B)\,\bm c=E\,\bm c,
\label{eq:eig}
\end{equation}
where $h(B)$ is the interior Hamiltonian matrix including $\mathcal L(B)$, $\bm c$ the vector of expansion coefficients, and
\begin{equation}
B=\mathrm{Re}\big[\bm H^{+\prime}(a_m)\,\bm H^+(a_m)^{-1}\big]\quad(\text{symmetrized}),
\label{eq:B}
\end{equation}
in the narrow-resonance approximation. $E$ and $B$ are iterated to self-consistency.

\emph{Widths and half-life.} The amplitudes follow from $u(a_m)=\bm H^+(a_m)\bm A$. With the interior part normalized, $\int_0^{a_m}\sum_\ell u_\ell^2\,dr=1$, the partial widths are
\begin{equation}
\Gamma_\ell=\hbar v_\ell\,|A_\ell|^2,\qquad v_\ell=\frac{\hbar k_\ell}{\mu},
\label{eq:gamma}
\end{equation}
and the total width, the branching ratios and the partial $\alpha$-decay half-life are
\begin{equation}
\Gamma=\sum_\ell\Gamma_\ell,\qquad b_\ell=\frac{\Gamma_\ell}{\Gamma},\qquad T_{1/2}^\alpha=\frac{\hbar\ln2}{P_0\,\Gamma},
\label{eq:obs}
\end{equation}
where $v_\ell$ is the velocity in channel $\ell$ and $P_0$ the $\alpha$ preformation probability.

\subsection{Selection of the decaying state}\label{sec:selection}
\begin{figure}[!t]
\centering
\includegraphics[width=\columnwidth]{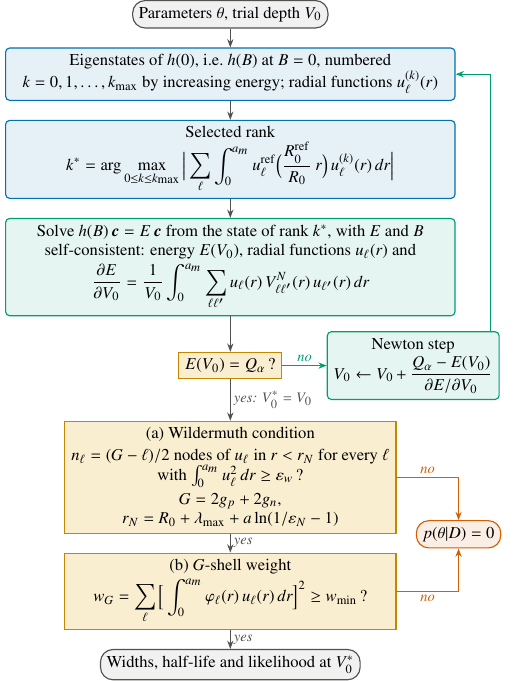}
\caption{Selection of the decaying state and of the depth $V_0$ for parameters $\theta$. Radial functions are normalized on $[0,a_m]$; $E$ and $B$ follow from Eqs.~\eqref{eq:eig} and \eqref{eq:B}, and $\partial E/\partial V_0$ is the Hellmann--Feynman slope. The reference state $u^{\rm ref}_\ell$ is the only eigenstate of $h(0)$ at the parameters of Ref.~\cite{NiRen2010} (radius $R_0^{\rm ref}$) that passes (a) and (b) when each state near $\Qa$ is placed at $\Qa$ by its own $V_0$; it is renormalized after stretching. In (a)~\cite{WildermuthTang1977,NiRen2010}, $G$ is the number of oscillator quanta of the relative motion, $g_p$ ($g_n$) that of the lowest proton (neutron) shell not completely filled in the daughter, $\lambda_{\max}=\max_\kappa\lambda_\kappa$, $\varepsilon_N$ the fraction of its depth to which the potential of that orientation has fallen at $r_N$, and $\varepsilon_w$ the smallest channel weight for which the nodes are checked. In (b), $\varphi_\ell$ is the eigenfunction of $h(0)$ with $n_\ell$ nodes in channel $\ell$ for $\beta_2=\beta_4=0$. $p(\theta|D)$ is the posterior density, Eq.~\eqref{eq:post}.}
\label{fig:selection}
\end{figure}

The decaying state and the depth $V_0$ are fixed for each parameter set as shown in Fig.~\ref{fig:selection}.

\subsection{Data and likelihood}\label{sec:like}
The data and the corresponding model values are
\begin{gather}
\bm y=\Big(\log_{10}T_{1/2}^\alpha,\ \ln\frac{I_2}{I_0},\ \ln\frac{I_4}{I_0},\ \ln\frac{I_6}{I_0}\Big),\nonumber\\
\bm y^{\rm mod}=\Big(\log_{10}\frac{\hbar\ln2}{P_0\Gamma},\ \ln\frac{\Gamma_2}{\Gamma_0},\ \ln\frac{\Gamma_4}{\Gamma_0},\ \ln\frac{\Gamma_6}{\Gamma_0}\Big),
\end{gather}
where $T_{1/2}^\alpha=T_{1/2}/B_\alpha$ is the partial $\alpha$-decay half-life, with $T_{1/2}$ the half-life and $B_\alpha$ the $\alpha$ branching of \nuc{252}{Cf}; $I_\ell$ is the $\alpha$ intensity to the daughter state with $I=\ell$; and the model values are computed at $E=\Qa$ from Eqs.~\eqref{eq:gamma} and \eqref{eq:obs}. The likelihood is
\begin{equation}
L=\frac{1}{\sqrt{(2\pi)^4\det C}}\exp\!\Big(-\frac12\,\bm r^{\mathrm T}C^{-1}\bm r\Big),\qquad \bm r=\bm y^{\rm mod}-\bm y,
\end{equation}
where $C=C_{\rm exp}+\mathrm{diag}(\sigma_T^2,\sigma_b^2,\sigma_b^2,\sigma_b^2)$ is the covariance matrix and $\sigma_T$ and $\sigma_b$ are the fixed model-discrepancy terms for $\log_{10}T_{1/2}^\alpha$ and for each logarithmic ratio. The experimental covariance $C_{\rm exp}$ follows from linear error propagation; it is block diagonal, with
\begin{equation}
\begin{split}
C_{\rm exp}^{TT}&=\frac{(\Delta T_{1/2}/T_{1/2})^2+(\Delta B_\alpha/B_\alpha)^2}{(\ln10)^2},\\
C_{\rm exp}^{\ell\ell'}&=\delta_{\ell\ell'}\Big(\frac{\Delta I_\ell}{I_\ell}\Big)^2+\Big(\frac{\Delta I_0}{I_0}\Big)^2,\quad \ell,\ell'=2,4,6,
\end{split}
\label{eq:cov}
\end{equation}
where $\Delta X$ is the experimental uncertainty of $X$ and the second term is the correlation through the common $I_0$.

\subsection{Posterior, evidence and emulator}
The posterior of the free parameters $\theta$ is
\begin{equation}
\begin{split}
p(\theta|D)&\propto\int dV_0\,\pi(\theta)\,\pi(V_0)\,\delta\big(E(V_0;\theta)-\Qa\big)\,L(\theta,V_0)\\
&=\pi(\theta)\,\pi(V_0^*)\,\big|\partial E/\partial V_0\big|^{-1}_{V_0^*}\,L(\theta,V_0^*),
\end{split}
\label{eq:post}
\end{equation}
where $\theta=(R_0,a,R_C,\beta_2,\beta_4,\log_{10}P_0)$, $D$ denotes the data, $\pi(\theta)$ and $\pi(V_0)$ are the priors, and the $\delta$ function is the $\Qa$ likelihood in the limit of negligible $\Qa$ uncertainty. The posterior is sampled with emcee~\cite{emcee}, an affine-invariant ensemble sampler, using differential-evolution moves~\cite{terBraak2006,terBraak2008}.

\emph{Evidence and Bayes factor.} When the posterior splits into regions $\Theta_k$, distinguished by the rank of the selected state, the evidence and the prior mass of region $k$ are
\begin{equation}
\begin{split}
Z_k&=\int_{\Theta_k}\pi(\theta)\,\pi(V_0^*)\,\big|\partial E/\partial V_0\big|^{-1}_{V_0^*}\,L(\theta,V_0^*)\,d\theta,\\
\pi_k&=\int_{\Theta_k}\pi(\theta)\,d\theta,
\end{split}
\label{eq:Z}
\end{equation}
with $\pi(\theta)$ normalized over the full parameter space. The posterior probability of region $k$ is $Z_k/\sum_jZ_j$, and the Bayes factor of region $k$ against region $j$,
\begin{equation}
B_{k,j}=\frac{Z_k/\pi_k}{Z_j/\pi_j},
\label{eq:BF}
\end{equation}
is the ratio of the likelihoods averaged over the prior within each region, i.e.\ the posterior odds $Z_k/Z_j$ divided by the prior odds $\pi_k/\pi_j$.

\emph{Emulator.} At $E=\Qa$, the depth $V_0^*$ is an eigenvalue of
\begin{equation}
\big[h_0(B)-\Qa\big]\,\bm x=V_0\,h_N\,\bm x,
\label{eq:sturm}
\end{equation}
where $h_0(B)$ and $-V_0h_N$ are the parts of $h(B)$ without and with the nuclear potential, and $h_N$ is the mesh matrix of $-V^N_{\ell\ell'}(r)/V_0$. Equation~\eqref{eq:sturm} is solved with an eigenvector-continuation emulator~\cite{Frame2018,Konig2020}, which projects it onto the subspace spanned by exact eigenvectors (the selected state and its neighbors) at training points drawn from the posterior; the exact solution is used when the relative residual $\rho=\|[h_0(B)-\Qa-\tilde V_0h_N]\,\tilde{\bm x}\|/\allowbreak\|\tilde V_0h_N\tilde{\bm x}\|$ exceeds a tolerance, where $\tilde{\bm x}$ and $\tilde V_0$ are the emulated eigenvector on the mesh and its eigenvalue and $\|\cdot\|$ is the Euclidean norm.

\section{Inputs and numerical settings}\label{sec:inputs}

\subsection{Nuclear inputs}\label{sec:nuclear-inputs}
The excitation energies of the ground-band states of \nuc{248}{Cm} are $\varepsilon_\ell=0$, $43.4$, $143.8$ and $298.9$\,keV for $\ell=0,2,4,6$~\cite{Nesaraja2025}, and the decay energy is $\Qa=6.21695(4)$\,MeV~\cite{AME2020}. The daughter radius $R_d$ and the reference parameter set $(R_0,a,R_C,\beta_2,\beta_4)$ of the state selection (Sec.~\ref{sec:sel-settings}) are taken from Ref.~\cite{NiRen2010}; $R_d$ is kept fixed, and $R_0$, $a$ and $R_C$ of this set are the centers of the Gaussian priors (Table~\ref{tab:prior}).

\subsection{Data and model discrepancy}
The partial half-life $T_{1/2}^\alpha$ is obtained from the half-life and the $\alpha$ branching of \nuc{252}{Cf}~\cite{ENSDF252}. The $\alpha$ intensities to the $0^+$, $2^+$, $4^+$ and $6^+$ states are $84.1(4)$, $15.1(9)$, $0.25(12)$ and $0.0020$ per 100 $\alpha$ decays~\cite{Nesaraja2025,ENSDF252}. The $6^+$ value~\cite{Baranov1970} has no quoted uncertainty; an uncertainty of $50\%$ is assumed. The correlation coefficients through $I_0$ in Eq.~\eqref{eq:cov} are below $10^{-3}$. The model-discrepancy terms are $\sigma_T=0.1$ and $\sigma_b=0.1$; the sensitivity of the results to these choices is given in Sec.~\ref{sec:evidence}.

\subsection{Numerical solution}
The matching radius is $a_m=14$\,fm, the outer radius $R_{\rm out}=360$\,fm, and the interior basis has $N=120$ functions per channel, so that Eq.~\eqref{eq:eig} has dimension 480. The widths satisfy $\Gamma/\Qa<10^{-28}$ and the norm of the wave function between $a_m$ and $R_{\rm out}$ is below $10^{-7}$, which justifies Eqs.~\eqref{eq:B} and \eqref{eq:gamma}; the half-life and the branches change by less than $0.3\%$ when $a_m$ (12--16\,fm), $N$ (100--160) and $R_{\rm out}$ (up to 1000\,fm) are varied.

\subsection{Selection settings}\label{sec:sel-settings}
The reference state is found at the parameters of Sec.~\ref{sec:nuclear-inputs} by placing each eigenvector of rank 30--49 at $E=\Qa$ with its own depth $V_0$ and testing it; only rank 44, with $V_0=155.15$\,MeV, passes tests (a) and (b) of Fig.~\ref{fig:selection}. The overlap search covers the 61 lowest eigenvectors ($k_{\max}=60$); the rank $k^*$ it selects varies with $\theta$ (Sec.~\ref{sec:two}). Since the daughter has more than 82 protons and more than 126 neutrons, $g_p=5$ and $g_n=6$, which gives $G=22$~\cite{WildermuthTang1977,NiRen2010} and $n_\ell=11,10,9,8$ radial nodes in the channels $\ell=0,2,4,6$. The thresholds are $\varepsilon_N=\varepsilon_w=0.01$, so that $r_N=R_0+\lambda_{\max}+a\ln99$, and $w_{\min}=0.5$.

\subsection{Sampling and emulator}
\begin{table}[t]
\centering
\caption{Model parameters and priors. Gaussian priors (center $\pm$ width) are truncated at $\pm3$ widths; their centers are the values of Ref.~\cite{NiRen2010}. The depth $V_0$ is fixed by $\Qa$ at every point [Eq.~\eqref{eq:post}]; its prior is never binding.}
\label{tab:prior}
\footnotesize\setlength{\tabcolsep}{4pt}
\begin{tabular}{lll}
\toprule
parameter & meaning & prior \\
\midrule
$R_0$ & radius of $V_N$ & Gaussian, $8.006\pm0.4$\,fm \\
$a$ & diffuseness of $V_N$ & Gaussian, $0.5745\pm0.1$\,fm \\
$R_C$ & Coulomb radius & Gaussian, $9.444\pm0.5$\,fm \\
$\beta_2$ & quadrupole deformation of $V$ & uniform, $[0.10,0.35]$ \\
$\beta_4$ & hexadecapole deformation of $V$ & uniform, $[-0.20,0.15]$ \\
$\log_{10}P_0$ & preformation probability & uniform, $[-2,0]$ \\
$V_0$ & depth of $V_N$ & uniform, $[100,250]$\,MeV \\
\bottomrule
\end{tabular}
\end{table}

\begin{figure}[t]
\centering
\includegraphics[width=\columnwidth]{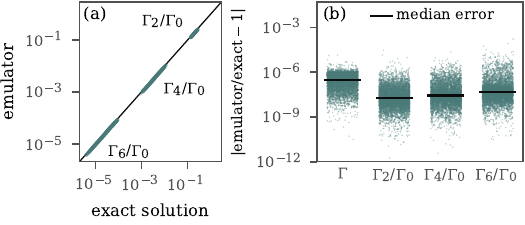}
\caption{Emulator and exact solution at 5604 posterior points outside the training sets. Each dot is one posterior parameter set solved with both methods. (a) Ratios of the partial widths; the line marks equal values. (b) Relative errors of the emulator at these points; the lines mark the median errors.}
\label{fig:ec}
\end{figure}

The sampler uses 12 walkers and $1.5\times10^4$ steps, of which the first third is discarded; every parameter has at least 155 integrated autocorrelation times. In each region the emulator is trained at 80 posterior points (subspace dimension $\approx170$), and the tolerance on $\rho$ is $3\times10^{-5}$. Figure~\ref{fig:ec} compares it with the exact solution at 5604 posterior points outside the training sets: the relative errors are below $2\times10^{-4}$, negligible compared with the model discrepancies $\sigma_T=\sigma_b=0.1$. The ranks and selection criteria agree at all 200 held-out points tested per region. The emulator speeds up the sampling by a factor of 5.5.

\section{Results}

\subsection{Two disconnected solutions}\label{sec:two}
\begin{figure}[t]
\centering
\includegraphics[width=\columnwidth]{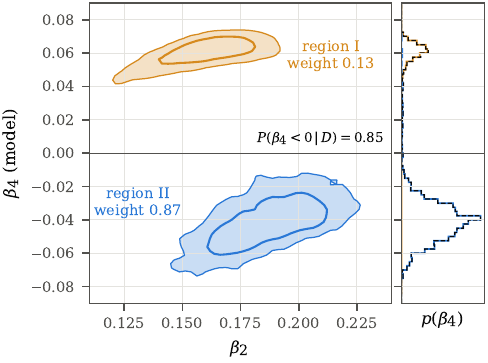}
\caption{Posterior in the $(\beta_2,\beta_4)$ plane (68\% and 95\% contours) for the two regions, with their posterior probabilities. Right: marginal distribution of $\beta_4$ for each region (weighted by its probability) and for the combined posterior (dashed).}
\label{fig:post}
\end{figure}

\begin{figure}[t]
\centering
\includegraphics[width=\columnwidth]{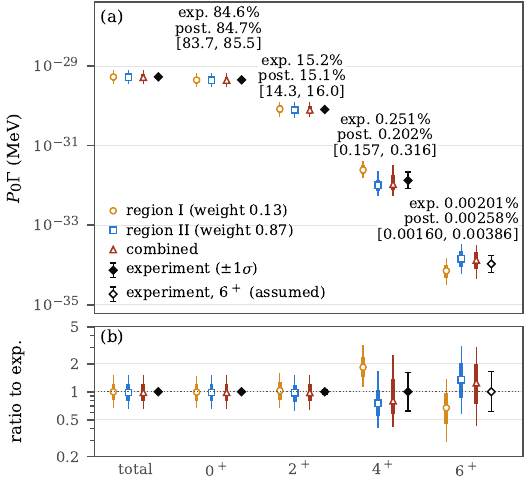}
\caption{(a) Total and partial $\alpha$-decay widths $P_0\Gamma$ and $P_0\Gamma_\ell$ for region I, region II and the combined posterior (markers: medians; thick and thin bars: 68\% and 95\% intervals), compared with experiment ($\pm1\sigma$; open symbol: assumed $6^+$ uncertainty). The numbers give the branching ratios in percent: experiment, normalized to the four channels, and the median and 68\% interval of the combined posterior. (b) Ratio to the experimental widths.}
\label{fig:widths}
\end{figure}

Exploratory chains show that the posterior consists of two regions in which the selected state has rank 42 (region I) or 43 (region II) in the spectrum; no chain moves between them. Each region is therefore sampled separately, with the rank restricted to $\le42$ or $\ge43$ (the chains reach ranks 41 and 44 in less than $2\%$ of the samples), and the regions are combined with their evidences $Z_k$ [Eq.~\eqref{eq:Z}]. Table~\ref{tab:post} and Fig.~\ref{fig:post} summarize the result. The regions overlap in $R_0$, $a$, $R_C$ and $P_0$, and both reproduce the half-life and the $2^+$ branch (Fig.~\ref{fig:widths}). They differ in $\beta_4$: region I has $\beta_4=+0.061$ and overestimates the $4^+$ branch by a factor of 1.9, region II has $\beta_4=-0.041$ and fits all four data within $0.21\sigma$ at its best point.

\begin{table}[t]
\centering
\caption{Posterior medians and 68\% intervals in the two regions. Branching ratios are normalized to the four channels; the experimental values are $84.6$, $15.2$, $0.251$ and $0.00201\%$. $\chi^2_{\min}$ is the smallest $\chi^2$ of the four data.}
\label{tab:post}
\footnotesize\setlength{\tabcolsep}{3pt}
\begin{tabular}{lcc}
\toprule
 & region I (rank 42) & region II (rank 43) \\
\midrule
$\beta_2$ & $0.161\,[0.147,0.174]$ & $0.187\,[0.170,0.204]$ \\
$\beta_4$ & $+0.061\,[0.056,0.066]$ & $-0.041\,[-0.053,-0.029]$ \\
$R_0$ (fm) & $8.10\,[7.82,8.41]$ & $8.11\,[7.85,8.39]$ \\
$a$ (fm) & $0.59\,[0.51,0.67]$ & $0.60\,[0.52,0.68]$ \\
$R_C$ (fm) & $9.46\,[9.01,9.91]$ & $9.58\,[9.16,10.00]$ \\
$P_0$ & $0.18\,[0.05,0.52]$ & $0.26\,[0.07,0.62]$ \\
$b_4$ (\%) & $0.46\,[0.40,0.55]$ & $0.19\,[0.15,0.24]$ \\
$b_6$ (\%) & $0.0014\,[0.0009,0.0019]$ & $0.0028\,[0.0019,0.0040]$ \\
$\chi^2_{\min}$ & $1.97$ & $0.11$ \\
$\ln Z$ & $-11.750(11)$ & $-9.858(20)$ \\
posterior probability & $0.13$ & $0.87$ \\
\bottomrule
\end{tabular}
\end{table}

\begin{figure}[t]
\centering
\includegraphics[width=\columnwidth]{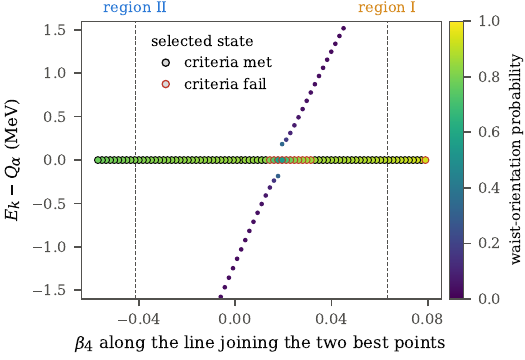}
\caption{Eigenvalues $E_k$ of $h(0)$ [Eq.~\eqref{eq:eig}] within $1.6$\,MeV of $\Qa$ at $81$ points on the straight line between the maximum-posterior points of region~I and region~II (dashed lines). All parameters vary linearly along the line, and $\beta_4$ serves as the coordinate. At every point $V_0$ is re-solved so that the selected state lies at $E_k=\Qa$. Each colored dot is one eigenstate at one point, colored by its probability of the waist orientation; the selected state is drawn larger, with a black outline where the selection criteria hold and a red outline where they fail.}
\label{fig:crossing}
\end{figure}

\subsection{Origin: an avoided crossing}
Figure~\ref{fig:crossing} follows the eigenvalues along the line joining the two best points. In both regions the selected state is the same, with the $\alpha$ particle mostly in the waist orientation (probability $0.81$--$0.90$). Between the regions, a second state, with the $\alpha$ particle closer to the symmetry axis and one radial node more, passes through $\Qa$. The nuclear potential does not couple different orientations; only the weaker channel-dependent terms of Eq.~\eqref{eq:cc}, mainly the centrifugal term, do. The two levels therefore come within $0.2$\,MeV of each other without crossing, and near the closest approach the two states mix strongly (waist probabilities $0.55$ and $0.34$). The selected state is the lower level in region I and the upper one in region II, hence ranks 42 and 43. Where the mixing is strong the selection criteria fail and the posterior vanishes, which disconnects the two regions; even at the edges of this band, where the criteria still hold, the predicted $2^+$ branch is $2.6$ times too large on the region~I side and $6$ times too small on the region~II side.

\subsection{Bayesian evidence}\label{sec:evidence}
The posterior odds of region II against region I are $Z_{\rm II}/Z_{\rm I}=6.6$ (Table~\ref{tab:post}). Divided by the prior odds $\pi_{\rm II}/\pi_{\rm I}=0.179/0.138$, from $6000$ prior draws classified with the same selection procedure, they give the Bayes factor $B_{\rm II,I}=5.1\pm0.3$ [Eq.~\eqref{eq:BF}], ``positive'' evidence on the scale of Ref.~\cite{KassRaftery1995}. Of $\ln B=1.63$, $0.93$ comes from the better fit of region II (half the difference of $\chi^2_{\min}$) and $0.70$ from its wider posterior (the 68\% interval of $\beta_4$ is $0.024$ wide, against $0.010$ in region I). For the sign of $\beta_4$ alone, the probability of $\beta_4<0$ rises from $0.23$ in the prior (restricted to parameter sets that pass the selection) to $0.85$, a Bayes factor of $19$.

The result is stable against the fixed hyperparameters: $\sigma_b=0.05$--$0.2$ gives $B=6.5$--$3.5$, an assumed $6^+$ uncertainty of $30$--$100\%$ gives $5.4$--$4.4$, and $\sigma_T$ has no effect because $P_0$ absorbs the half-life. It depends, however, on the $6^+$ datum: the value $0.0074(22)$ deduced from $\gamma$-ray intensity balance~\cite{Lederer1963}, which the evaluation does not adopt, would exclude region I ($B\sim10^4$, a rough estimate from reweighting).

\subsection{An independent check: the quadrupole moment of \texorpdfstring{\nuc{248}{Cm}}{248Cm}}
\begin{figure}[t]
\centering
\includegraphics[width=\columnwidth]{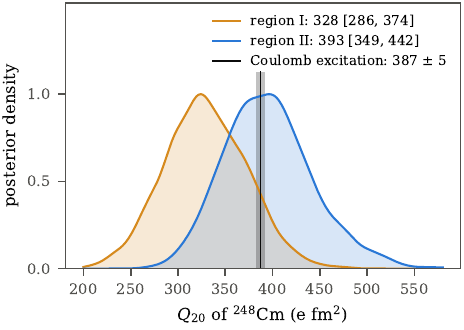}
\caption{Posterior of the quadrupole moment $Q_{20}=3Z_dR_C^2\beta_2/4\pi$ of \nuc{248}{Cm} implied by the decay data in each region (each scaled to unit maximum; median and 68\% interval in the legend), compared with the value from $B(E2)$.}
\label{fig:check}
\end{figure}

Outside the daughter, the Coulomb quadrupole coupling in Eq.~\eqref{eq:coul} depends on the charge distribution only through the intrinsic quadrupole moment $Q_{20}=\int\rho_{\rm ch}\,r^2Y_{20}\,d^3r$, where $\rho_{\rm ch}$ is the intrinsic charge density of the daughter in units of $e$. In the model,
\begin{equation}
Q_{20}=\frac{3Z_dR_C^2\beta_2}{4\pi},\qquad B(E2;0^+\!\to2^+)=Q_{20}^2\ \ (K=0\ \text{rotor}).
\end{equation}
{\emergencystretch=1em The evaluated $B(E2;2^+\!\to0^+)=324(8)$\,W.u.~\cite{Nesaraja2025}, measured by Coulomb excitation~\cite{Bemis1973,Czosnyka1986}, gives $Q_{20}=387\pm5$\,e\,fm$^2$; the rotational character of the band is established in Ref.~\cite{Czosnyka1986}. This quantity is not used in the inference. The decay data alone predict $Q_{20}=393\,[349,442]$\,e\,fm$^2$ in region II and $328\,[286,374]$\,e\,fm$^2$ in region I (Fig.~\ref{fig:check}): the favored solution reproduces the measured value, the other is 15\% low.\par}

\section{Discussion}

The results hold within the present model, with three limitations. First, the two regions are separated because the selected state is an eigenstate of the interior Hamiltonian; a diabatic treatment, in which the two states cross, would be a different model whose evidence could be compared with the present one. The preferred region lies farther from the crossing (Fig.~\ref{fig:crossing}) and is expected to be less affected by this choice. Second, $\beta_2$ and $\beta_4$ are parameters of the $\alpha$--daughter potential, not charge deformations: although the Coulomb part reproduces $Q_{20}$, the nuclear deformation length $R_d\beta_2=1.28$\,fm (region II) is only $57\%$ of the charge deformation length $2.24$\,fm obtained from $B(E2)$ with $R=1.2A^{1/3}$\,fm~\cite{Raman2001}. Third, the decay data fix only the product $P_0\Gamma$, whose posterior interval ($\pm20\%$) is set by the model discrepancy $\sigma_T$.

The approach applies to any nucleus whose fine structure is poorly known, such as superheavy nuclei: deformations inferred from $\alpha$ decay may then be non-unique, and the Bayesian evidence quantifies how strongly the data prefer each solution.

\section{Conclusions}

A Bayesian coupled-channels analysis of the $\alpha$ decay of \nuc{252}{Cf} shows that the fine-structure data admit two disconnected deformation solutions for the $\alpha$--\nuc{248}{Cm} system, separated by an avoided crossing between $\alpha$-cluster eigenstates of different orientation. The Bayesian evidence favors the solution with negative $\beta_4$, which also reproduces the measured quadrupole moment of \nuc{248}{Cm}, not used in the inference. The two solutions predict $4^+$ branches of $0.46\%$ and $0.19\%$ (Table~\ref{tab:post}), whereas the measured value, $0.25(12)\%$, has an experimental uncertainty of $48\%$; a more precise measurement of the $4^+$ $\alpha$ intensity would distinguish them.

\section*{Acknowledgments}
\begin{sloppypar}
This work was supported by the National Natural Science Foundation of China (Grants No.~12475132 and No.~12535009), by the National Key R\&D Program of China (Contract No.~2023YFA1606503), and by the Fundamental Research Funds for the Central Universities.
\end{sloppypar}

\bibliographystyle{elsarticle-num}
\bibliography{refs}
\end{document}